\documentclass{JFM-FLM_Au}
\usepackage{amsmath}

\providecommand\e[1]{\times10^{#1}}

\lefttitle{K. Sarras, R. Maranelli, P. J. Schmid and T. Sayadi}
\righttitle{Journal of Fluid Mechanics}

\title{Ensemble-based optimisation of wall actuation promoting
transition in a flat-plate boundary layer}

\author{Konstantinos Sarras\aff{1,2}, Riccardo Maranelli\aff{1,3},
Peter J. Schmid\aff{4} \and Taraneh Sayadi\aff{1}}

\affiliation{\aff{1}MACS Laboratory, Conservatoire National des Arts et M\'etiers
(CNAM), 75003 Paris, France
\aff{2}von Karman Institute for Fluid Dynamics, 1640 Sint-Genesius-Rode, Belgium
\aff{3}DAAA, ONERA, Institut Polytechnique de Paris, 92190 Meudon, France
\aff{4}Mechanical Engineering, King Abdullah University of Science and Technology (KAUST),
Thuwal 23955, Saudi Arabia}

\corresau{Konstantinos Sarras, \email{konstantinos.sarras@lecnam.net}}

\begin{document}

\maketitle

\begin{abstract}
Among the classical transition scenarios in a forced flat-plate boundary layer, fundamental (K-type), subharmonic (H-type) or oblique, the chosen path usually depends on the details of an imposed disturbance environment. Here, this choice is left to the nonlinear flow through optimisation. Blowing and suction strategies at the wall superpose a planar Tollmien–Schlichting (TS) wave and two oblique-wave pairs, at the TS frequency and at half of it, each with a free amplitude and phase. An ensemble-variational method, which requires only forward simulations of the nonlinear governing equations, then seeks the combination that maximises the finite-time growth of downstream disturbance energy at a fixed amplitude budget. Starting from a TS-dominated seed, the optimiser shifts the budget away from the TS wave within three iterations and settles with 82\% on the subharmonic oblique pair. The optimum yields 35 times the response of the seed with 23\% less input energy, outperforms each individual disturbance family and, unlike the seed, drives the boundary layer to breakdown. Its largest gains arise in components that are never forced: streaks and mean-flow distortion. Reference simulations show that the oblique pair grows at its linear rate while its quadratic interaction generates the streaks, a signature of oblique transition. The initial seed, by contrast, excites H-type secondary instability through its strong TS wave. Although the free phases would allow it to tune this resonance, the optimiser suppresses the TS wave, indicating that oblique transition represents the more efficient route at finite amplitude.
\end{abstract}
%\begin{keywords}
%boundary layer stability, transition to turbulence, variational methods
%\end{keywords}

%===================================================================
\section{Introduction}
\label{sec:intro}
%===================================================================
Transition in flat-plate boundary layers is a quintessential process in wall-bounded shear flows, which undergo similar stages from laminar to turbulent motion. Previous studies have typically isolated individual stages, enabling linear or weakly nonlinear analyses about the initial or quasi-saturated intermediate states.

At low external disturbance levels, transition often begins with the amplification of Tollmien–Schlichting (TS) waves. At amplitudes of about one per cent, these waves become unstable to three-dimensional disturbances \citep{herbert1988}, whose characteristics determine the subsequent breakdown. In fundamental, or K-type, transition \citep{klebanoff1962}, oblique secondary waves share the TS frequency and form streamwise-aligned $\Lambda$-vortices. In subharmonic, or H-type, transition, they have half the TS frequency and form a resonant triad with the primary wave \citep{craik1971}, producing staggered $\Lambda$-vortices \citep{kachanov1984}. Oblique transition, by contrast, requires no TS wave: a pair of oblique waves interacts nonlinearly to generate streamwise vortices, whose lift-up produces streaks that eventually break down \citep{schmid1992,berlin1999,reddy1998}. All three routes have been reproduced by direct numerical simulation \citep{rist1995,berlin1999,sayadi2013}.

In nearly all of these studies, however, the scenario is decided before the computation starts. The disturbance is built to excite one
particular route: a TS wave with a fundamental or a subharmonic oblique pair, or an oblique pair on its own. The numerical simulation
then illustrates how that route develops. It does not establish, however, whether the flow would take the same route if the initial disturbance were left undetermined, and that is the question we address here. For a fixed
disturbance amplitude, which scenario brings about transition most efficiently and most effectively? Linear theory can produce only part of the answer. Secondary-instability analysis predicts that subharmonic resonance outgrows fundamental resonance at a given TS amplitude
\citep{herbert1988}. Non-modal analysis identifies oblique waves as the most effective way of generating streaks \citep{schmid2001,monokrousos2010}. These results rank the individual ingredients; the routes themselves, however, differ in how the waves interact nonlinearly, so only the nonlinear dynamics can decide between them.

Optimisation offers a way to let the flow make that choice. Adjoint-based methods have been used to find optimal initial conditions and the minimal seed for transition  \citep{cherubini2011,kerswell2018}. They have also been used to design wall blowing and suction strategies that delay transition, both in linear theory \citep{cathalifaud2000,pralits2002} and in the nonlinear regime \citep{zuccher2004}. For sustained forcing,
\citet{rigas2021} extended resolvent, or input-output analysis to triadic interactions by harmonic balance. They found that the single-frequency volumetric forcing that maximises the mean skin friction is a pair of oblique waves whose nonlinear interactions drive streaks, and that H-type resonance appears once the TS harmonic is also admitted. This is the closest precedent for our question. Like other approaches, though, it relies on adjoint equations, as well as a truncation of the solution to a small number of harmonics.

Ensemble-variational (EnVar) methods need neither. The control is represented in a low-dimensional subspace drawn from a prior
covariance, and the gradient is estimated from an ensemble of independent forward simulations, so the nonlinear solver can be used as it stands. EnVar was developed for data assimilation \citep{lorenc2003}. It has since been applied to flow reconstruction \citep{mons2016,buchta2021}, shape optimisation \citep{lorente2023} and open-loop flow control \citep{maranelli_envar}. In transitional flows, 
\citet{jahanbakhshi2019} used it on a Mach $4.5$
boundary layer to find the amplitudes and relative phases of a few inflow modes that cause the earliest transition at a fixed energy. The
same authors later used it to optimise wall heating and roughness for transition delay 
\citep{jahanbakhshi2021,jahanbakhshi2023}.

In this study we use the EnVar formulation of \citet{maranelli_envar} to optimise wall blowing and suction in an incompressible flat-plate boundary layer. The forward model is a three-dimensional nonlinear direct numerical simulation. Instead of prescribing a scenario,
however, we leave the composition of the incoming disturbance open. The actuation consists of a planar TS wave, the fundamental
oblique pair, and the subharmonic oblique pair. Each component has a free amplitude, and the two oblique pairs also have a free phase relative to the TS wave. The optimiser can thus reach K-type, H-type and oblique transition, and the three scenarios compete for a fixed actuation amplitude. 

%The objective is to maximise a gain in downstream disturbance energy, over a finite time horizon, while constrained by a fixed initial amplitude budget. The optimisation starts from a TS-dominated disturbance of the classical kind, and the result shows which combination the full nonlinear dynamics selects. To identify the route that the optimised disturbance follows, we compare its response with reference simulations in which each scenario is forced on its own. These comparisons separate secondary instability from oblique transition.

%===================================================================
\section{Formulation and method}
\label{sec:method}
%===================================================================

%We consider a flat-plate boundary layer forced by wall blowing and
%suction through a narrow strip, and seek the actuation that maximises the
%finite-time gain of downstream disturbance energy at a fixed budget.

\subsection{Governing equations and objective}
\label{sec:gov}

We consider a flat-plate boundary layer governed by the incompressible Navier–Stokes equations and forced by wall blowing and suction through a narrow strip. Spatial lengths are non-dimensionalised by the displacement thickness $\delta^*_0$ at a reference station, velocities by the free-stream velocity $U_\infty$, and time by the convective scale $\delta^*_0/U_\infty$. This choice then defines the Reynolds number $\Rey=U_\infty\delta^*_0/\nu=250$, and the local Reynolds number as $Re_x =(\Rey/1.7208)^2+x \Rey$. The three-dimensional velocity ${\boldsymbol u}$ and
pressure $p$ then satisfy
\begin{equation}
  \partial_t {\boldsymbol u}
  + ( {\boldsymbol u}\cdot\nabla) {\boldsymbol u}
  = -\nabla p + \Rey^{-1}\nabla^2 {\boldsymbol u} ,
  \qquad \qquad \nabla\cdot {\boldsymbol u} = 0 ,
  \label{eq:ns}
\end{equation}
with free-stream conditions in the far field and no-slip conditions at the wall, except over the actuation strip, where a wall-normal velocity $v_b(x,z,t)$ is prescribed (${\boldsymbol u}(x,0,z,t)=(0,v_b,0)$), subject to zero net mass flux. We decompose the velocity field according to ${\boldsymbol u}=\boldsymbol U+\boldsymbol u'$, where $\boldsymbol U(x,y)$ is the steady, two-dimensional, non-parallel solution of \eqref{eq:ns} without actuation, and solve for the three-dimensional perturbation velocity $\boldsymbol u'$, retaining every nonlinear
term. In our study, we seek the actuation $v_b$ that maximises the perturbation energy at a user-specified final time $T$ in a downstream measurement window, or
\begin{equation}
\max_{\|\boldsymbol w\|=w_{\max}}\, J(\boldsymbol w)
= \frac{1}{\|\boldsymbol w\|^2}\int_{\Omega_m}|\boldsymbol u'(\boldsymbol x,T)|^2
\,\mathrm dx\,\mathrm dy\,\mathrm dz,
\label{eq:J}
\end{equation}
where the integration domain $\Omega_m = \{Re_x\in[1.65,2.2]\e{5},\ y\le10\}$ is the measurement window and $\|\boldsymbol w\|$ is the Euclidean norm of the ensemble coefficients, whose fixed value $w_{\max}$ sets the budget (see \S\,\ref{sec:envar}). The objective $J$ is a finite-time energy gain, the forced counterpart of the optimal
growth $G(T)=\max\|\boldsymbol u'(T)\|^2/\|\boldsymbol u'(0)\|^2$ of linear theory \citep{schmid2001,akervik2007} and of its nonlinear extensions \citep{monokrousos2011,kerswell2018}, with the input represented by the coefficient norm $\|\boldsymbol w\|^2$ of the actuation rather than by the energy of an initial condition. The integration horizon $T$ is set such that the forced wavetrain has filled the evaluation window (see \S\,\ref{sec:numerics}), at which time $J$ samples the established forced response, omitting the start-up transient. The window $\Omega_m$ spans from just downstream of the strip to upstream of breakdown, excluding the actuator near field while capturing the actuation-selected transition route. The full-domain energy, by contrast, would be dominated by subsequent breakdown and saturate once the flow becomes fully turbulent.

\subsection{Ensemble-variational optimisation}
\label{sec:envar}

%The objective of our optimisation depends on the actuation merely through a nonlinear simulation and is therefore maximised with an ensemble-variational (EnVar) method, which avoids an adjoint formulation and instead requires only forward simulations. 
Following \citet{maranelli_envar}, the control is restricted to the span of an ensemble, expressed as $v_b(\boldsymbol w)=\sum_{i=1}^{N_{\mathrm{ens}}}w_iE_i$,
of admissible wall-actuation modes $E_i$ with coefficients
$\boldsymbol w$, which effectively provides a reduced representation of the control space. The members of this space are constructed and weighted using a prior covariance $B$ and represent the disturbance mechanisms relevant to boundary-layer transition (see \S\,\ref{sec:ribbon}). Each component of the sought sensitivities is given by the directional derivative $DJ(v_b)[E_i]$ of the objective along one member,
\begin{equation}
  \frac{\partial J}{\partial w_i}
  = D J(v_b)[E_i]
  \simeq
  \frac{J(v_b+\varepsilon E_i)-J(v_b)}{\varepsilon},
  \qquad \qquad i=1,\ldots,N_{\mathrm{ens}},
  \label{eq:ensemble_gradient}
\end{equation}
such that the full gradient in the original control space is never required. Each evaluation of $J$ requires one nonlinear simulation over $[0,T]$; the $N_{\mathrm{ens}}+1$ simulations are independent, require neither an adjoint nor a linearised model or stored trajectory, and retain all nonlinear interactions. For $\varepsilon=10^{-3}$, the Jacobian approximation is converged to within $0.4\,\%$.

Since the response is nonlinear, the optimisation must be posed at a prescribed actuation level, or budget. We measure the actuation by the norm of its coefficients and fix it as $\|\boldsymbol w\|=w_{\max}$, such that every candidate solution receives the same input, while only the share and phase of each family are optimised. Mathematically, the budget constraint confines $\boldsymbol w$ to a sphere. The geometric constraint follows \citet{skene2022}: the gradient is projected onto the sphere's tangent space, an L-BFGS direction is computed, and trial points are retracted onto the sphere during backtracking.

\subsubsection{The ribbon ensemble}
\label{sec:ribbon}

\begin{figure}
    \centering
    \setlength{\tabcolsep}{3pt}
    \begin{tabular}{llll}
     (a) & (b) & (c) & \\
    \includegraphics{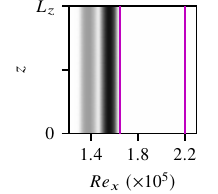} &
    \includegraphics{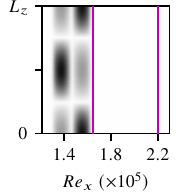} &
    \includegraphics{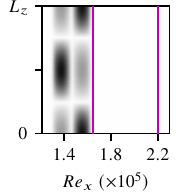} & \\
    \includegraphics{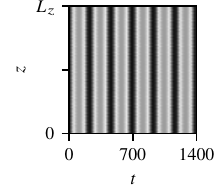} &
    \includegraphics{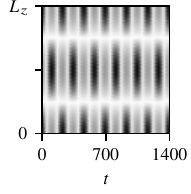} &
    \includegraphics{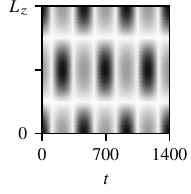} &
    \hspace*{-4pt}\raisebox{0pt}[0pt][0pt]{\includegraphics{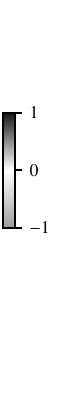}}
    \end{tabular}
    \vspace{-1em}
    \caption{The ensemble members: (a) two-dimensional (2D), (b) fundamental (F)
    and (c) subharmonic (SH) oblique pair, cosine quadratures. Top: wall velocity
    over $(Re_x,z)$ at $t=0$, with the measurement window $\Omega_m$ between the magenta lines. Bottom: wall velocity over $(t,z)$ at the peak of
    $\chi$; six periods at $\omega$ in (a,b), three at $\omega/2$ in
    (c). All panels are normalised by their maxima.}
    \label{fig:ensemble}
\end{figure}

The ensemble defines the actuations accessible to the optimiser and comprises the three classical disturbances generated by a vibrating ribbon in controlled-transition experiments: a planar TS wave (2D), a fundamental (F) and a subharmonic (SH) oblique pair, each with free amplitudes and phases. This gives $N_{\mathrm{ens}}=5$ directions:
one for the planar wave and two quadratures for each oblique pair. A
separable prior $B=B_x\otimes B_z\otimes B_t$, with Gaussian
correlation kernels of lengths $\ell_x=25$, $\ell_z=22$ and $\ell_t=15$, sets
their common streamwise shape and the amplitude of each direction for a
given coefficient-norm budget. The streamwise factor $B_x$ is confined
by a smooth window to a strip of plateau width $100$
($Re_x=1.344$--$1.594\e5$, local $Re_{\delta^*}\approx630$--$690$),
comparable to one TS wavelength. All members share its leading
eigenvector $\chi$, projected to zero mean such that every member has
zero net flux and is normalised to unit maximum. The spanwise and temporal
directions are prescribed rather than taken from the leading
eigenvectors of $B$, at the local Reynolds number of the ribbon, where
the displacement thickness is $2.64\,\delta^*_0$: the TS frequency
$\omega=0.0269$ (with $F=\omega\nu/U_\infty^2=1.08\e{-4}$, close to the
K-type frequency $F=1.1\e{-4}$ of \citet{rist1995}) and $\beta=0.05$ (corresponding to $L_z=125.7$). Since the spanwise
and temporal covariances are periodic, these Fourier modes are also
eigenvectors of the corresponding factors of $B$. The resulting
actuation (figure~\ref{fig:ensemble}) is
\begin{equation}
  v_b = \chi(x)\Big[c_{\mathrm{2D}}a_{\mathrm{2D}}\cos\omega t
  + \cos\beta z\,\big\{c_{\mathrm F}a_{\mathrm F}\cos(\omega t-\phi_{\mathrm F})
  + c_{\mathrm{SH}}a_{\mathrm{SH}}\cos(\tfrac12\omega t-\phi_{\mathrm{SH}})\big\}\Big],
  \label{eq:ribbon}
\end{equation}
where
$a_{\mathrm{2D}}=w_1/w_{\max}$,
$a_{\mathrm F}=|(w_2,w_3)|/w_{\max}$ and
$a_{\mathrm{SH}}=|(w_4,w_5)|/w_{\max}$
are the family amplitudes normalised by the budget, yielding 
$a_{\mathrm{2D}}^2+a_{\mathrm F}^2+a_{\mathrm{SH}}^2=1$. The
coefficients $c_{\mathrm{2D}}=2.00\e{-3}$, $c_{\mathrm F}=2.43\e{-3}$
and $c_{\mathrm{SH}}=2.47\e{-3}$ convert these values into physical
wall-velocity amplitudes, with $c_j=w_{\max}\max|E_j|$ representing the peak wall velocity when the full budget is assigned to family $j$. The planar-wave phase is taken as the zero reference. The oblique phases remain free, since their phase relative to the primary wave determines whether a resonance is driven constructively \citep{kachanov1984}.

%===================================================================
\section{Numerical method}
\label{sec:numerics}
%===================================================================

The forward model consists of direct numerical simulations of the perturbation equations using Dedalus~v3 \citep{burns2020}. Spatial discretisation employs Fourier bases in the streamwise ($x$) and spanwise ($z$) coordinates and a Chebyshev basis in the wall-normal ($y$) direction, with $3/2$ dealiasing. Time integration is performed using the implicit--explicit RK443 scheme with $\Delta t=0.4$ ($580$ time steps per TS period, CFL number $\approx0.1$). A fringe region \citep{nordstrom1999} damps perturbations and enforces streamwise periodicity. The computational domain, with $L_x=1680$, $L_y=50,$ and $L_z=125.7$, comprises an inlet sponge, the physical region ($Re_x=1.2$--$3.5\e5$), an outlet sponge, and a reshaping buffer, discretised using $N_x=672$ ($28$--$38$ points per TS wavelength), $N_y=48$ and $N_z=64$ points, with a weak sponge for $y\ge35$ and a high-order spectral filter in $x$ and $z$. 
%The base flow, converged on the same grid, matches the Blasius displacement thickness to $0.12\,\%$ and the entrainment velocity to $0.3\,\%$. 
The forced wavetrain propagating at $0.56\,U_\infty$, fills the window by $t\approx600$. For a time horizon of $T=1250$, the response has settled and $J$ is void of start-up transients. To compare the controls downstream, each state at $T$ is evolved to $t=4000$, when the response is saturated (shifting the averaging window by one subharmonic period $P=4\upi/\omega$ changes the mean skin friction by less than $1\%$ at every $Re_x$). Statistics are then collected over $t\in[4000,4000+2P]$.
%===================================================================
\section{Results}
\label{sec:results}
%===================================================================

\subsection{Optimisation trajectory and optimal actuation}
\label{sec:path}

\begin{figure}
  \centering
  \includegraphics{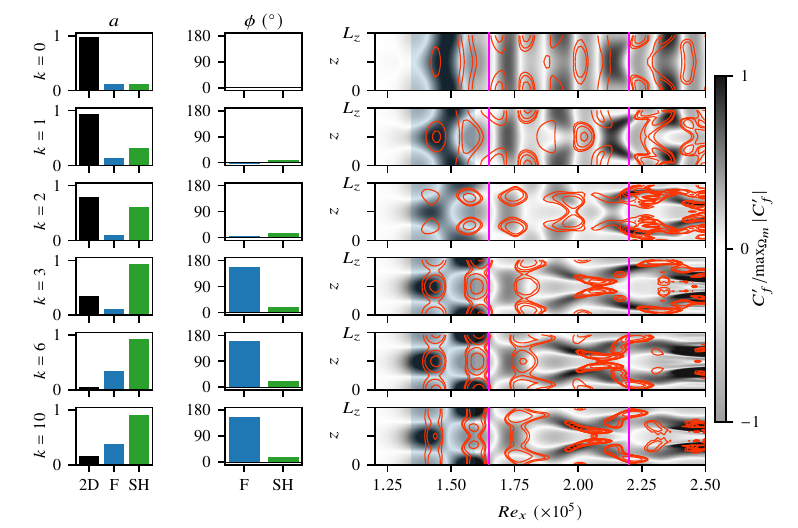}
  \caption{Selected steps $k$ of the optimisation. Left: family amplitudes $a$. Centre: oblique phases $\phi$. Right: the flow response at $t=T$: perturbation skin friction $C_f'=(2/\Rey)\,\partial u' /\partial y|_{y=0}$ (greyscale), normalised by its maximum in the window $\Omega_m$ and $Q$-criterion contours on a near-wall plane (red, same levels in every row). Shading: actuation strip; magenta lines: measurement window.}
  \label{fig:iterations}
\end{figure}

The optimisation is initialised with a seed corresponding to the classical configuration of a secondary instability: a dominant planar wave accompanied by weak oblique pairs \citep{klebanoff1962,kachanov1984,herbert1988}. The amplitudes are set in the ratio $8:1:1$, with $97\,\%$ of the actuation budget allocated to the planar wave, and the phases of each oblique wave set to zero. Within three steps (see table~\ref{tab:traj} and figure~\ref{fig:iterations}) the optimiser substantially redistributes the actuation budget. The planar amplitude diminishes from $0.985$ to $0.357$, the subharmonic amplitude rises sevenfold to $0.927$ with a phase of about $20^\circ$, the fundamental pair, free to grow on the same terms, barely changes. The objective $J$ grows thirtyfold, with the wall footprint turning into $Q$ cores staggered by half a spanwise wavelength. After this rapid reorganisation, the composition settles at $3\%$ planar, $15\%$ fundamental and $82\%$ subharmonic of the full budget after $k=10$ iterations, with the last three steps exhibiting at most a $0.3\,\%$ change in $J$. The Hessian of $J$ on the budget sphere is negative definite, confirming that the optimum is a local maximum.

\begin{table}
  \centering
  \begin{tabular}{cccccccc}
    $k$ & $a_{\mathrm{2D}}$ & $a_{\mathrm{F}}$ & $\phi_{\mathrm{F}}$ &
    $a_{\mathrm{SH}}$ & $\phi_{\mathrm{SH}}$ & $J/J_0$ &
    $\langle v_b^2\rangle/\langle v_b^2\rangle_0$ \\[3pt]
    $0$ & $0.985$ & $0.123$ & $0^\circ$   & $0.123$ & $0^\circ$  & $1$     & $1$ \\
    $1$ & $0.937$ & $0.130$ & $0^\circ$   & $0.324$ & $11^\circ$ & $3.03$  & $0.977$ \\
    $2$ & $0.786$ & $0.092$ & $6^\circ$   & $0.612$ & $16^\circ$ & $10.5$  & $0.915$ \\
    $3$ & $0.357$ & $0.112$ & $158^\circ$ & $0.927$ & $19^\circ$ & $29.9$  & $0.797$ \\
    %$4$ & $-0.170$ & $0.329$ & $167^\circ$ & $0.929$ & $22^\circ$ & $30.4$  & $0.771$\\
    $6$ & $0.058$ & $0.341$ & $162^\circ$ & $0.938$ & $21^\circ$ & $34.7$  & $0.765$ \\
    %$8$ & $0.152$ & $0.370$ & $160^\circ$ & $0.916$ & $20^\circ$ & $35.3$  & $0.770$ \\
    $10$& $0.166$ & $0.388$ & $158^\circ$ & $0.907$ & $19^\circ$ & $35.4$  & $0.770$ 
    \\
    2D  & $1$ & $0$     & --          & $0$     & --         & $0.68$  & $1.007$ \\
    F   & $0$ & $1$     & --          & $0$     & --         & $3.27$  & $0.744$ \\
    SH  & $0$ & $0$     & --          & $1$     & --         & $29.2$  & $0.768$ \\
  \end{tabular}
  \caption{Optimisation trajectory with $k$ as the accepted step ($k=0$ is the seed; steps 4, 5, 7, 8 and 9 are omitted) and, below, each separate family carrying the entire budget. Family amplitudes $a$ and phases $\phi$ relative to the planar wave in \eqref{eq:ribbon}, objective $J$ and physical wall
  energy $\langle v_b^2\rangle$ relative to the seed ($J_0=32.2$,
  $\langle v_b^2\rangle_0=8.44\e{-8}$). By design, all states lie on the sphere
  $\|\boldsymbol w\|=w_{\max}$.}
  \label{tab:traj}
\end{table}

The input energy, $\langle v_b^2\rangle=(TL_xL_z)^{-1}\int_0^T\!\!\iint v_b^2\,
\mathrm{d}x\,\mathrm{d}z\,\mathrm{d}t$, meanwhile falls to $0.77$ of the seed value, making the response per unit input energy rise about $46$-fold. Consequently, the oblique actuation yields a far larger response with less energy than the TS-dominated scenario, which is in line with the lower energy thresholds of oblique transition \citep{schmid1992,reddy1998}. Maximising the response per unit input energy directly, (at fixed
$\langle v_b^2\rangle$), produces the same scenario, placing $83\,\%$ of the energy into the subharmonic pair (not shown). In isolation (see bottom of table~\ref{tab:traj}), the planar wave results in $J/J_0=0.68$ and a value $52$ times below the optimum. Concurrently, without a planar wave neither oblique pair can resonate, resulting in the fundamental pair giving $9\,\%$ and the subharmonic pair $83\,\%$ of the optimum. In the latter case, the remaining $17\,\%$ come from $15\,\%$ of the budget on the fundamental pair at a phase of about $160^\circ$, which no single family can reproduce. 

\subsection{The optimum drives oblique transition}
\label{sec:flow}

\begin{figure}
  \centering
  \includegraphics{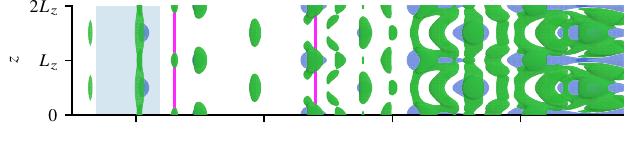}\\[-6pt]
  \includegraphics{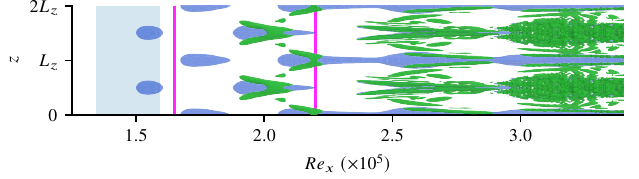}
  \caption{Plan view of the flow driven by the seed (top) and the optimum, $k=10$ (bottom), at $t=4000$. Green: isosurfaces of the $Q$-criterion, at $Q=7.6\e{-7}$ (top) and $Q=8\e{-6}$ (bottom) in units of $(U_\infty/\delta^*_0)^2$. Blue: low-speed regions, $u'=-0.019$ (top) and $u'=-0.044$ (bottom). Actuation strip and measurement window marked as in figure~\ref{fig:iterations}.}
  \label{fig:iso}
\end{figure}

\begin{figure}
  \centering
  \begin{tabular}{ll}
   (a) & (b) \\
  \includegraphics[width=0.40\textwidth]{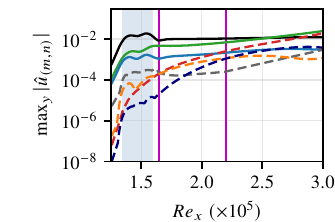} &
  \includegraphics[width=0.40\textwidth]{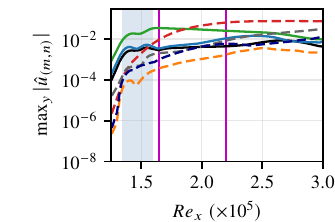}
  \end{tabular}
  \caption{Harmonic amplitudes $\max_y|\hat u_{(m,n)}|$ (spanwise wavenumber $m\beta$, frequency $n\omega/2$) for (a) the seed and (b) the optimum, over $t \in [4000,4000+2P]$. Forced (solid): $(0,2)$ planar TS (black), $(1,\pm1)$ subharmonic (green), $(1,2)$ fundamental (blue). Generated (dashed): $(2,0)$ streaks (red), $(0,0)$ mean-flow distortion (grey), $(1,3)$ (orange), $(2,2)$ (navy). Actuation strip and measurement window marked as in figure~\ref{fig:iterations}.}
  \label{fig:harmonics}
\end{figure}

At $t=4000$, with the response nonlinearly saturated, the seed produces spanwise-coherent approximate TS rollers with an aligned modulation (see figure~\ref{fig:iso}, top). The optimum, by contrast, produces staggered $\Lambda$-shaped structures, separated by half a spanwise wavelength, developing atop low-speed streaks from $Re_x\approx1.9\e5$. Farther downstream, beyond $Re_x\approx2.4\e5$, these structures elongate and the streaks eventually break down (see figure~\ref{fig:iso}, bottom). This observation is also reflected in the content of the harmonic components $\hat u_{(m,n)}$, with $m\beta$ the spanwise wavenumber and $n\omega/2$ the frequency (figure~\ref{fig:harmonics}). Across the window, the amplitudes of the forced components, from seed to optimum, change as follows: the planar wave decreases from $1.07\,\%$ to $0.44\,\%$ of $U_\infty$, while the subharmonic and fundamental oblique pairs increase from $0.69\,\%$ to $3.48\,\%$ and from $0.22\,\%$ to $1.09\,\%$, respectively. The strongest amplification, however, occurs in components that are not directly forced: the streaks $(2,0)$ grow from $0.25\,\%$ to $6.54\,\%$, and the mean-flow distortion $(0,0)$ from $0.03\,\%$ to $0.86\,\%$. Both terms are quadratic products of the oblique pair, which linear input--output analysis cannot capture, but nonlinear approaches \citep{rigas2021,bozic2026} can. The interactions with the oblique pair generate higher harmonics ($m \ge 3$), which account for $18\,\%$ of the optimal $J$ and $0.01\,\%$ of the seed, highlighting the value and importance of retaining the full nonlinear dynamics.

\begin{figure}
  \centering
  \begin{tabular}{ll}
   (a) & (b) \\
  \includegraphics[width=0.40\textwidth]{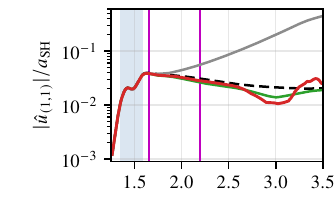} &
  \includegraphics[width=0.40\textwidth]{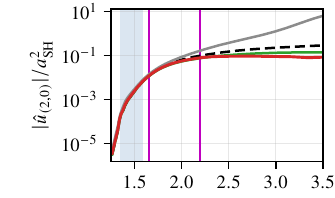} \\
   (c) & (d) \\
  \includegraphics[width=0.40\textwidth]{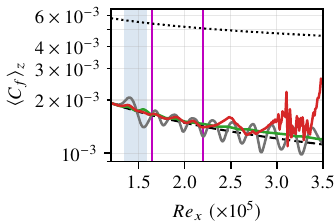} &
  \includegraphics[width=0.40\textwidth]{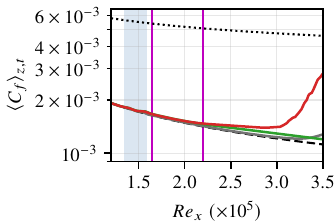}
  \end{tabular}
  \caption{(a) Subharmonic oblique-pair amplitude $\max_y|\hat u_{(1,1)}|/a_{\mathrm{SH}}$ and (b) streak amplitude $\max_y|\hat u_{(2,0)}|/a_{\mathrm{SH}}^2$ for the seed (grey), the optimum (red) and pure subharmonic forcing at the full budget (green). Black dashed: pure subharmonic forcing at $1/20$ of the budget, which serves as the linear reference in (a) and the quadratic reference in (b). (c,d) Skin friction $C_f=(2/\Rey)\,\partial u/\partial y|_{y=0}$, same colours, averaged (c) in $z$ at $t=4000$ and (d) in $z$ and over $t\in[4000,4000+2P]$. Dashed: Blasius laminar solution $0.664\,Re_x^{-1/2}$; dotted: turbulent correlation $0.455/\ln^2(0.06\,Re_x)$. Actuation strip and measurement window marked as in figure~\ref{fig:iterations}.}
  \label{fig:mechanism}
\end{figure}

The subharmonic pair can grow either through H-type secondary instability driven by a TS wave \citep{herbert1988,kachanov1984}, or linearly, generating streaks through nonlinear interactions and lift-up, as in oblique transition \citep{berlin1999}. To distinguish these mechanisms, we use small-amplitude pure subharmonic forcing as a linear reference for the pair, normalised by $a_{\mathrm{SH}}$, and its self-interaction as a quadratic reference for the streaks. In the window, the optimal pair remains within $0.91$--$0.98$ of the linear reference, and its streaks within $0.80$--$0.99$ of the quadratic reference (figure~\ref{fig:mechanism}a,b), indicating an oblique-transition route, consistent with the optimal single-frequency forcing of \citet{rigas2021}. Unlike their optimum, which switched to H-type resonance when the TS harmonic was admitted, ours retains a weak TS wave despite allowing free phases. By contrast, the seed's strong planar wave amplifies the pair and streaks to $1.8$ and $1.7$ times their respective references, revealing an H-type mechanism that the optimiser could have exploited but instead suppressed.

The spanwise-averaged skin friction (figure~\ref{fig:mechanism}c,d) remains close to the Blasius curve for both the seed and pure subharmonic forcing, with only a moderate increase. The optimum, however, progressively raises the mean skin friction, reaching $9\,\%$ above the laminar value over $Re_x=2.2$--$2.6\e5$. Beyond $Re_x\approx3\e5$, it rises rapidly, reaching twice the laminar value by $Re_x\approx3.4\e5$, signalling boundary-layer breakdown. Therefore, even though skin friction was not optimised, the oblique route emerges not only as the preferred mechanism of the optimiser, but also as the most effective scenario promoting transition.

%===================================================================
\section{Conclusions}
\label{sec:conclusions}
To determine the most effective transition route in flat-plate boundary layers, we recast the competition between K-type, H-type and oblique transition as a finite-amplitude optimisation problem. Upstream wall blowing and suction, combining a planar TS wave with fundamental and subharmonic oblique pairs of free amplitudes and phases, was optimised at a fixed budget using an ensemble-variational method based solely on nonlinear simulations. The three scenarios thus competed on equal terms, allowing nonlinear dynamics to select the preferred route.

Starting from a TS-dominated seed, the optimiser shifted the budget to the subharmonic oblique pair within three iterations and converged to a local maximum, confirmed by the Hessian, with $82\%$ on that pair, $15\%$ on the fundamental pair and $3\%$ on the TS wave. This actuation yields 35 times the window energy of the seed with $23\%$ less wall energy, and $21\%$ more than the best single-family forcing. Most of the gain lies in streaks and mean-flow distortion, which are not directly forced and thus arise through nonlinear interactions. 

%The optimum, unlike the seed or pure subharmonic forcing, drives the flow to breakdown within the domain.

The selected route is oblique transition: the pair grows at its linear rate, while its quadratic interaction generates streaks through lift-up. The seed instead follows H-type secondary instability, which the optimiser suppresses. The weak fundamental pair, aligned with the TS wave at about $160^\circ$, contributes the remaining $17\%$ of the objective and appears to participate in the ultimate breakdown. This route agrees with non-modal analysis \citep{monokrousos2010} and the optimal forcing of \citet{rigas2021}, but not with their switch to H-type resonance once the TS harmonic is admitted. Whether this discrepancy reflects the objective, forcing type or harmonic truncation remains an open question.

Two broader conclusions follow. First, the planar TS wave, the most unstable disturbance in the modal sense, is the least effective input, consistent with the lower energy thresholds of oblique transition \citep{schmid1992,reddy1998}. Strategies targeting TS waves to promote or delay transition may therefore address an energetically inferior route to turbulence. Second, the contribution of higher harmonics ($m\geq3$) to $18\%$ of the optimal gain highlights the importance of nonlinear interactions and the value of optimising against the full nonlinear forward model. The ensemble provides an explicit set of hypotheses for the transition route and can be extended to additional wavenumbers, frequencies and actuator positions. It is particularly attractive for solvers where adjoint methods are impractical or cumbersome, including compressible and turbulence-resolving simulations at higher Reynolds numbers. Both conclusions point in the direction of a renewed evaluation and investigation of transition scenarios -- away from linear, secondary, and weakly nonlinear approaches, away from restricted and narrow disturbance backgrounds, away from simple geometries and parameter regimes, and towards more realistic applications and environments.

%First, the modal ranking of disturbances is a poor guide at finite amplitude: the planar TS wave, i.e., the most unstable disturbance in the modal sense, is the least effective input, consistent with the lower energy thresholds of oblique transition  \citep{schmid1992,reddy1998}. As a consequence, strategies that target TS waves, whether to promote or to delay transition, may address an energetically inferior route to turbulence, with all its ramifications for operational safety and optimal design. Second, because nonlinear interactions ultimately decide the disturbance competition, with harmonics $m \geq 3$ alone contributing 18\% of the optimal gain, an optimiser that queries the full nonlinear forward model is well suited to the task. Its ensemble acts as an explicit set of hypotheses about the route to transition and can be enlarged with further wavenumbers, frequencies or actuator positions. Most importantly, it can be evaluated with solvers for which an adjoint is impractical or cumbersome, such as compressible or turbulence-resolving simulations at higher Reynolds number.

%Both conclusions point in the direction of a renewed evaluation and investigation of transition scenarios -- away from linear, secondary, and weakly nonlinear approaches, away from restricted and narrow disturbance backgrounds, away from simple geometries and parameter regimes, and towards more realistic applications and environments.

\begin{bmhead}[Funding.]
This work is part of the PostGenAI@Paris project, supported by the French government through the Agence Nationale de la Recherche (ANR) under the France 2030 program (reference: ANR-23-IACL-0007).
\end{bmhead}

\begin{bmhead}[Declaration of interests.]
The authors report no conflict of interest.
\end{bmhead}

\bibliographystyle{jfm}
\bibliography{paper}

\end{document}